%% file: main.tex
\documentclass{vgtc}                          %

\ifpdf%
  \pdfoutput=1\relax
  \usepackage{graphicx}
  \DeclareGraphicsExtensions{.pdf,.png,.jpg,.jpeg}
\else%
  \usepackage{graphicx}
  \DeclareGraphicsExtensions{.eps}
\fi%

\graphicspath{{figures/}{pictures/}{./}}
\usepackage{microtype}
\PassOptionsToPackage{warn}{textcomp}
\usepackage{textcomp}
\usepackage{mathptmx}
\usepackage{times}

\usepackage{cite}
\usepackage{booktabs}
\usepackage{amsmath}
\usepackage{balance}

\onlineid{1012}
\vgtccategory{Research}

\title{Who Paid for It? Evaluating Reasoning Cost in\\ AI-Mediated Visual Analytics}

\author{\authororcid{Aritra Dasgupta}{0000-0002-5551-5103} and \authororcid{Naga Datha Saikiran Battula}{0009-0003-7656-0194} \thanks{Both authors are with the New Jersey Institute of Technology.}}
\authorfooter{
\item Aritra Dasgupta and Naga Datha Saikiran Battula are with the New Jersey Institute of Technology.
}
\shortauthortitle{Dasgupta and Battula: Evaluating Reasoning Cost in AI-Mediated Visual Analytics}

\abstract{%
Visual analytics began with a cognitive ambition rather than a graphical one: it was defined as the science of analytical reasoning carried out through a principled combination of interactivity and visual representations of data. That ambition, while still relevant, needs to be reoriented in the modern AI era, where human-AI roles, systems, and tools will continue to evolve. The goal of this paper is to recalibrate what analytical reasoning looks like in human-AI collaboration, because that recalibration is what tells us how to evaluate and design these systems: a chart, a caption, or an interaction log can look thoroughly reasoned while a person did little more than approve what a model produced with minimal agency, and the visible trace gives no sign of the difference. An evaluation task only traces the system's reasoning, and a designer working from such evaluations has no signal about which parts of the reasoning the human should still be doing. What it cannot show is who actually paid the cost of the reasoning, and that is the question we think worth asking. 

The central position is this: instead of judging critical thinking by the coherence of the final artifact, we judge it by how the cost of reasoning is borne, passed on, or lost at each handoff. The handoffs are not chosen ad hoc; they are the encode-decode transitions that already structure a human-AI visualization pipeline, where intent becomes encoding, encoding becomes artifact, and artifact becomes interpretation. As it crosses a handoff, a reasoning element can sit in one of four states: transmitted, when the human bore the cost and the trace says so; offloaded, when the model bore it in the open; misattributed, when the model bore it, but the trace credits the human; and evaporated, when no one bore it, yet the artifact carries it anyway. Three of these four states can leave behind the same visible trace, so an evaluator who reads only the finished output cannot tell the reasoning an analyst genuinely did from the convincing appearance of reasoning that no one did. Asking the analyst does not rescue the judgment either: whoever is best placed to report on a handoff usually took part in it, and no one can honestly account for a cost they never paid. In high-consequence real-world settings, a clinician acting on a model's cohort or an analyst briefing a decision, tracking who paid at each handoff is what turns a trace into a diagnosis of collaboration gone wrong.%
}

\usepackage{tabularx}
\newcolumntype{R}{>{\hsize=1.5\hsize}X}
\newcolumntype{S}{>{\hsize=0.5\hsize}X}
\newcolumntype{Y}{>{\centering\arraybackslash}X}
\usepackage{amssymb}
\usepackage{tikz}
\usetikzlibrary{positioning, arrows.meta, backgrounds, fit}
\tikzset{
  pbox/.style={rounded corners, draw, align=center, text width=5.2cm, inner sep=3pt, minimum height=7mm, font=\footnotesize},
  phuman/.style={pbox, fill=blue!8, draw=blue!55},
  pai/.style={pbox, fill=orange!14, draw=orange!70},
  part/.style={pbox, fill=black!5, draw=black!45},
  pflow/.style={-{Latex[length=1.8mm]}, semithick},
  hlbl/.style={midway, right=0.5mm, font=\scriptsize\itshape, align=left},
  sgood/.style={font=\scriptsize\bfseries, text=green!45!black},
  sbad/.style={font=\scriptsize\bfseries, text=red!75!black},
}

\usepackage{xcolor}
\newcommand{\rev}[1]{\textcolor{black}{#1}}

\newif\ifshownotes
\shownotestrue

\begin{document}

\maketitle

\input{intro.tex}
\input{cost.tex}

\input{act.tex}

\input{handoff.tex}
\input{instrumenting.tex}
\input{evaluator.tex}
\input{relatedwork.tex}
\input{discussion.tex}

\balance
\bibliographystyle{abbrv-doi-hyperref}
\bibliography{references}
\end{document}

%% file: intro.tex
\section{Introduction}

For most of the two decades since the beginning of visual analytics as a research field~\cite{thomas_cook_2005}, research progress in visualization has spanned broadly three directions. One studies visual encoding and perceptually motivated design: how to map data to marks so that the structure is perceived accurately. A second, and more recent, study examined visualization as a medium of communication~\cite{franconeri2021science}. A third, which we consider core visual analytics (VA), combines data mining or machine-learning-based methods with interactive visualization to keep a human in the analytical loop~\cite{keim2008visual}. These traditions asked different questions about perception, rhetoric, and human-in-the-loop analysis, and, to the extent they evaluated reasoning at all, they did so in different ways and rarely operationalized it as the founding principles of visual analytics called for~\cite{dasgupta_eurova_2026}.

Generative AI collapses these once-separate research threads into a single workflow. Recent agenda-setting work~\cite{elmqvist_automating_2025} recasts the modern human-AI visualization pipeline as a continuous sequence (prepare, explore, schematize, report) in which AI amplifies, augments, empowers, and enhances each phase in turn. Encoding choices, communicative framing, and analytical reasoning, once studied separately, now unfold within a single chain of handoffs between humans and the model. The same agenda flags, phase by phase, the hazards that ride along with the merge, including automation bias, loss of agency, and cognitive atrophy, each of which is a way for humans to cede reasoning while the workflow still looks human-driven. This is why the calibration of reasoning must evolve with the pipeline. Thomas and Cook's definition~\cite{thomas_cook_2005} located reasoning in a human working through an interface; once reasoning is distributed across a human-AI chain, ``analytical reasoning facilitated by interactive visual interfaces'' no longer fixes whose reasoning is facilitated or who bears its cost. The evaluative question the AI era forces is not whether an interface facilitated reasoning, but who along the chain actually paid for it, and that is the reframing this position paper develops.

Evaluation in visualization has usually treated successful output, correct answers, or articulate reasoning traces as reasonable evidence that critical thinking occurred\rev{~\cite{lam_2012, north_2006}}. That inference is a blind spot: two pipelines can produce identical charts and interaction logs, yet in one the human instantiated the key assumptions and inferences while in the other the model did, and current practice cannot tell them apart because it inspects only the shared residue. \rev{A truncated-baseline chart is a concrete case: the same figure and the same click trail can result whether the analyst judged the truncation warranted or accepted a model's default without examining it.}
\rev{Our response is to change what evaluation looks at: not the coherence of that residue, but how the cost of reasoning is attributed across the pipeline's handoffs.}

Throughout, we use \textbf{reasoning} for the analytic work itself, which either the human or the model can perform, and \textbf{critical thinking} for the target of evaluation: whether the human bore the cost of the reasoning on which commitment depends, rather than inheriting it from the model or from no one. The question in our title, who paid for it, is a question of borne cost; reasoning cost is the quantity whose bearer we attribute. The reasoning elements we track, such as an element's purpose, the question at issue, its assumptions, and its inferences, are those of the critical-thinking tradition~\cite{paul_elder_2019}; our contribution is to evaluate not whether they are present but whether the human bore their cost. \rev{We define and disambiguate three terms that recur throughout: an \textbf{agent} is either party to a handoff, human or model; a \textbf{reasoning element} is one of the critical-thinking units just listed, the smallest unit whose cost we attribute; and to \textbf{commit} to an element is to endorse it and take responsibility for using it, something a person can do without having performed the reasoning behind it.}

This paper advances an evaluation position rather than a design model. The claim is not that visualization pipelines need a new process theory, but that current evaluation practice targets the wrong object: \rev{it reads the polished residue and cannot see who actually did the reasoning behind it.}

\rev{An exploratory reading of 60 post-LLM visual analytics systems first drew us to this claim.} These systems increasingly combine text and visualization in bidirectional workflows, and they expand the range of analytical agency, including systems in which the model proposes questions, selects evidence, chooses encodings, or produces visual summaries that the human mainly inspects or approves. Across these systems, assumptions appear to be among the most weakly surfaced components of reasoning, \rev{an association we read as motivation rather than evidence, and one that may leave them} especially vulnerable to hidden cost transfer across handoffs; we describe how we coded this in Section~\ref{sec:coding}.

%% file: cost.tex
\section{Reasoning Cost at the Handoff}

When the analytical workflow ran as a set of loosely joined activities, it was reasonable to evaluate its product: a finished chart, a report, an answer. In the post-GenAI era, that workflow becomes a single continuous sequence in which a model and a human take turns preparing, exploring, schematizing, and reporting~\cite{elmqvist_automating_2025}. However, the final outcome of the sequence does not explicitly reveal where the reasoning was performed. 

The founding definition of the field imagined a single analyst reasoning through an interface~\cite{thomas_cook_2005}; an AI-augmented pipeline spreads that reasoning across several agents, so locating who did the work is no longer predetermined. The cost of reasoning is now paid, or left unpaid, at the joints of the pipeline rather than at its end, and those joints are what we call \textbf{handoffs}: points at which one agent, whether human or model, passes partially formed reasoning to another to continue, encode, or act upon. An intent becomes a prompt, a prompt becomes a chart, and a chart becomes an interpretation, and each such passage is a chance for a reasoning cost to be borne, transferred, or quietly skipped while the pipeline still looks intact. 

This is what makes the \textit{handoff, rather than the endpoint, the natural unit of evaluation}: it is the smallest unit at which the question of who paid for the reasoning has a determinate answer, since an endpoint folds many handoffs together and averages that attribution away. The remainder of this section builds the handoff into an object of evaluation and then lays out the states a reasoning element can occupy as it crosses one.

\begin{figure}[tb]
\centering
\includegraphics[width=3.18in]{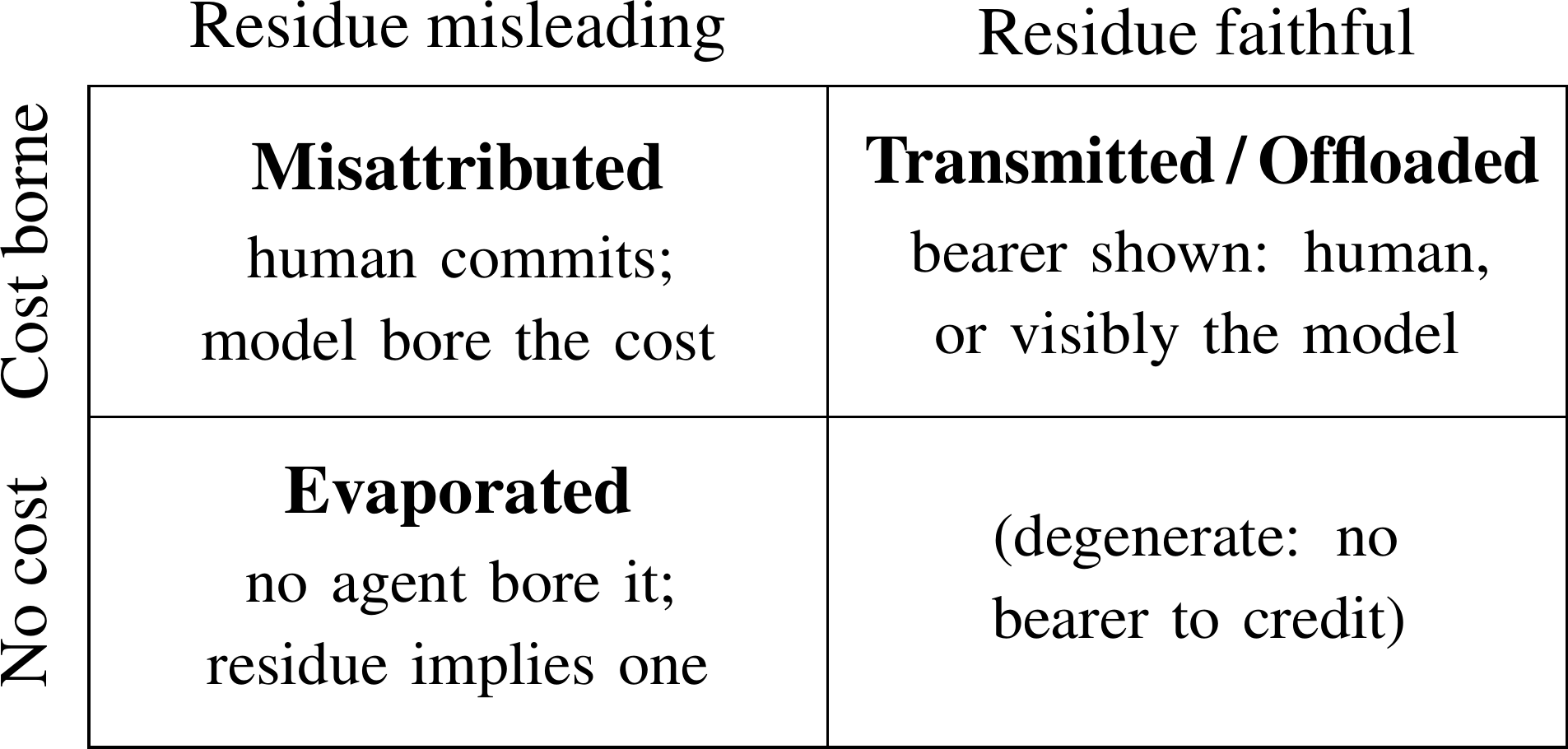}
\caption{The cost-attribution space. Rows ask whether some agent bore the element's cost; columns ask whether the residue faithfully indicates the bearer. Transmitted and offloaded share the faithful, cost-borne cell and differ only in whether the bearer is the human or, visibly, the model. The three states that can leave identical residue are transmitted, misattributed, and evaporated.}
\label{fig:space}
\end{figure}

\subsection{Handoffs as units of evaluation}

\par\noindent\textbf{A pipeline is a sequence of handoffs.} A human-AI visualization pipeline {is} a sequence of encode-decode handoffs: a human or model frames an intent, that intent is encoded into a visual or textual artifact, and another agent must decode the artifact to continue the analysis. The important point is that the encode-decode boundary is not a single seam at the end of production. It is a property of every handoff in the pipeline. These handoffs can manifest in several forms; each is a potential site of cost transfer or evaporation.: i) human to model when intent is prompted, model to human when a result is returned, ii) human to artifact when a chart is inspected, and iii) model to model when tools are chained, a

\par\noindent\textbf{Every handoff is a cost-attribution event.} At each one, some agent may bear the representational, algorithmic, or {meta-cognitive} cost a reasoning element demands {(the cost of holding the problem representation, of running the operation over it, and of deciding which operation to run, respectively, developed in Section~\ref{sec:dividing})}, or no agent may bear it at all. The artifact that survives the handoff may or may not faithfully indicate who paid that cost. Once human and AI traces intermingle, residues such as prompts, charts, captions, or approval and interaction logs~\cite{scholtz2006beyond} may no longer reliably indicate where reasoning occurred.

\par\noindent\textbf{The endpoint may be the wrong target.} A chart or answer sitting at the end of the pipeline is therefore too little to judge on. An evaluator who sees only the final artifact cannot tell whether an assumption, inference, or framing choice was reasoned through by the human, delegated knowingly to the model, inserted opaquely by the model, or never genuinely examined by either party.

\subsection{Dynamic cost-attribution}

\par\noindent\textbf{Two questions define a handoff's state.} {To trust what a handoff produced, an evaluator needs the answers to two independent questions. First, did some agent actually bear the cost the reasoning element requires, or did no one bear it? Second, does the residue the pipeline leaves behind faithfully indicate who bore that cost, or does it point to a different bearer? The first question is about the reasoning itself- whether it happened and who did it; the second is about the trace— whether it reports that honestly. Because the two are independent, their answers can diverge, and the AI era matters precisely because it pulls them apart: a residue can look faithful while crediting a bearer who paid nothing~(Figure~\ref{fig:space}).}

\par\noindent\textbf{The two faithful states.} {Two of the four states are faithful, meaning the residue honestly reports who bore the cost; they differ only in which agent that was. In the first, \textbf{transmitted}, the human bore the cost, and the trace says so, the honest baseline that most existing evaluations quietly assume. In the second, \textbf{offloaded}, the model bore the cost instead, but in the open, the delegation is visible, so the trace remains faithful to who did the reasoning work. Offloading is often benign and can be good design, yet it still differs from a human internalizing the reasoning. The two therefore share one cell, the faithful and cost-borne one, and part only over the bearer: the human, or, out in the open, the model.}

\par\noindent\textbf{Misattribution: participation without cost.} {The remaining two states are the misleading ones, where the residue no longer reports the bearer honestly.} When some agent bears the cost but the residue credits the wrong one, the element is \textbf{misattributed}. This is the participation-without-cost case: the human approves, relays, or lightly edits an AI-produced element, and the visible trace makes the reasoning look human-authored. What matters is not that the model helped, but that the handoff makes the locus of reasoning appear elsewhere than it was.

\par\noindent\textbf{Evaporation, and why the criterion is temporal.} {Consider a concrete case first. An analyst asks a model to summarize a quarterly sales dashboard, and the summary reports that a mid-year dip ``reflects a seasonal slowdown.'' No handoff ever grounded that claim: the analyst never tested it, the model offered it in passing, and the phrase flowed into the final report as if it were established. Ask afterward and the model will explain the seasonality fluently, but that account is generated on demand, not recovered from any point where the claim was actually checked. The interpretation now sits in the artifact, read as settled, though no agent ever paid for it.} When no agent bears the cost yet the artifact still carries the element as if it were earned, the element has \textbf{evaporated}. Evaporation is a distinct cell, not merely offloading with unfaithful residue: in offloading, some agent, usually the model, did bear the cost, whereas in evaporation, no handoff in the pipeline ever contained an instantiation event. \rev{The distinction lives in the pipeline's history, not in what can be produced afterward.}

On-demand reconstruction cannot carry the criterion: a model asked to justify an element will almost always produce a fluent, plausible rationale, regardless of whether any grounding was borne, and because that capability is unconditional, a criterion resting on it would cause nearly everything to read as offloaded. The criterion is therefore temporal: an element has evaporated when no handoff contained an instantiation event, and post-hoc reconstruction, by model or human, does not retroactively supply one. {This is the same re-derivation confound we concede for the transfer test below.} Detecting an instantiation event that leaves no residue is the open problem this framework identifies rather than solves, and we take stating it plainly to be more honest than a criterion a fluent model would defeat. The illusion-of-explanatory-depth literature shows this is not a hypothetical state at the human end of a handoff. 

\begin{figure}[tb]
\centering
\includegraphics[width=3.20in]{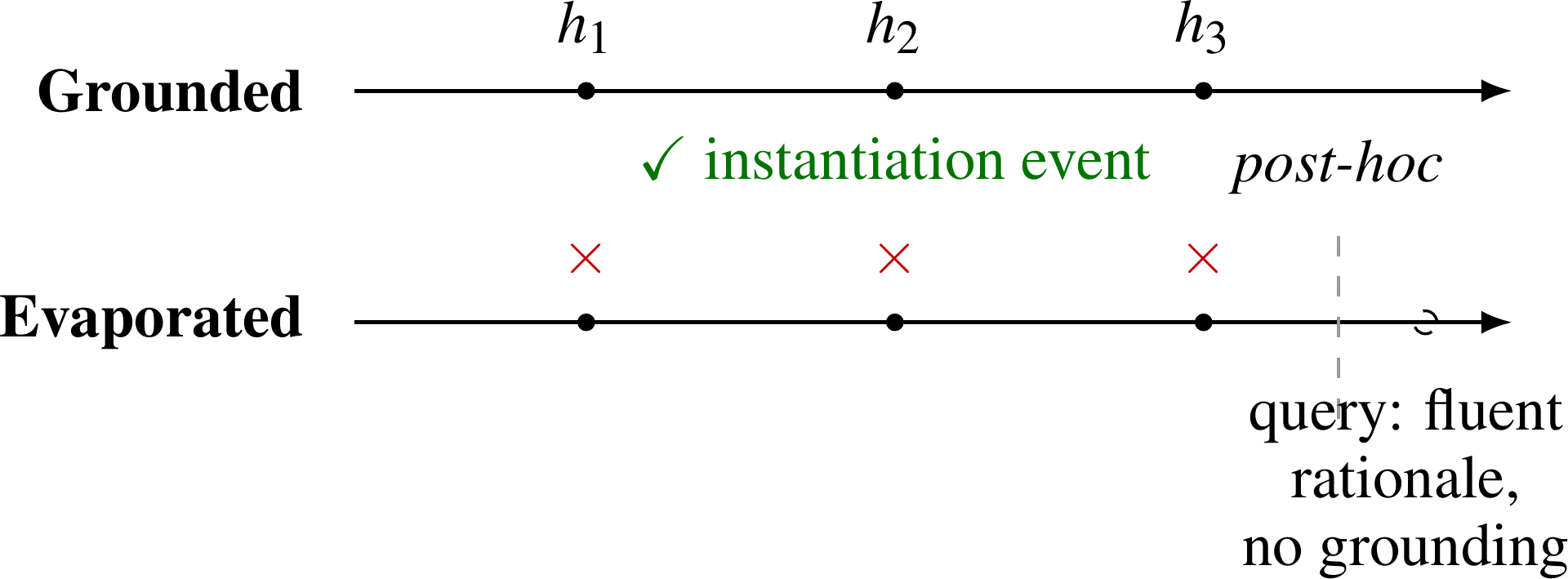}
\caption{The temporal criterion for evaporation. In the grounded case, some handoff $h_i$ contains an instantiation event. In the evaporated case, none does; a later on-demand reconstruction (query) yields a fluent rationale but provides no retroactive grounding, which is why the criterion is temporal rather than reconstructive.}
\label{fig:evap}
\end{figure}

People routinely believe they understand a mechanism they cannot actually explain~\cite{rozenblit_keil_2002}, and the same illusion has been demonstrated for AI explanations specifically, where users report an understanding that examination then dissolves~\cite{chromik_2021}. The illusion is strongest where the environment supplies real-time explanations with visible mechanisms~\cite{rozenblit_keil_2002}, an effect later attributed to the abstract construal such environments invite~\cite{alter_2010}. {A chart makes mechanism visible while leaving warrant implicit, reproducing this condition, which should make evaporation more likely in visual analytics than in text} (Figure~\ref{fig:evap}).

\par\noindent\textbf{{The identical-residue problem.}} Two of the four states are faithful, and two are misleading, but the bigger challenge is that three of them can look identical. When a reasoning element's cost leaves no behavioral trace, and embedded assumptions are the clearest case, the residue can be the same whether the element was transmitted, misattributed, or evaporated. Only offloading escapes the collision because its delegation is visible, which keeps its attribution faithful. An apparently sensible grouping or a plausible causal interpretation can look the same whether the reasoning behind it was internalized, misattributed, or never borne, so an evaluator who reads only the endpoint residue cannot separate the honest state from the two deceptive ones. We treat faithfulness as binary for clarity, though it is really graded; a caption may under-specify a bearer rather than mis-specify one, and we read the four states as corners of a continuous space rather than a claim that every handoff falls cleanly into one.

\par \noindent \textbf{Attribution is dynamic.} \rev{None of these states is a fixed property of an element; each is an assignment that can change from one handoff to the next. A misattribution or an evaporation introduced early does not stay put: downstream agents inherit a residue that already credits the wrong bearer, or none at all, and build on it as though it were sound, so that by the endpoint the error is baked into an artifact that looks settled. That is why attribution must be read dynamically, handoff by handoff, and never as a single verdict on the finished artifact.}

%% file: act.tex
\section{Dividing the Reasoning Act}
\label{sec:dividing}

\begin{figure*}[tb]
\centering
\includegraphics[width=6.32in]{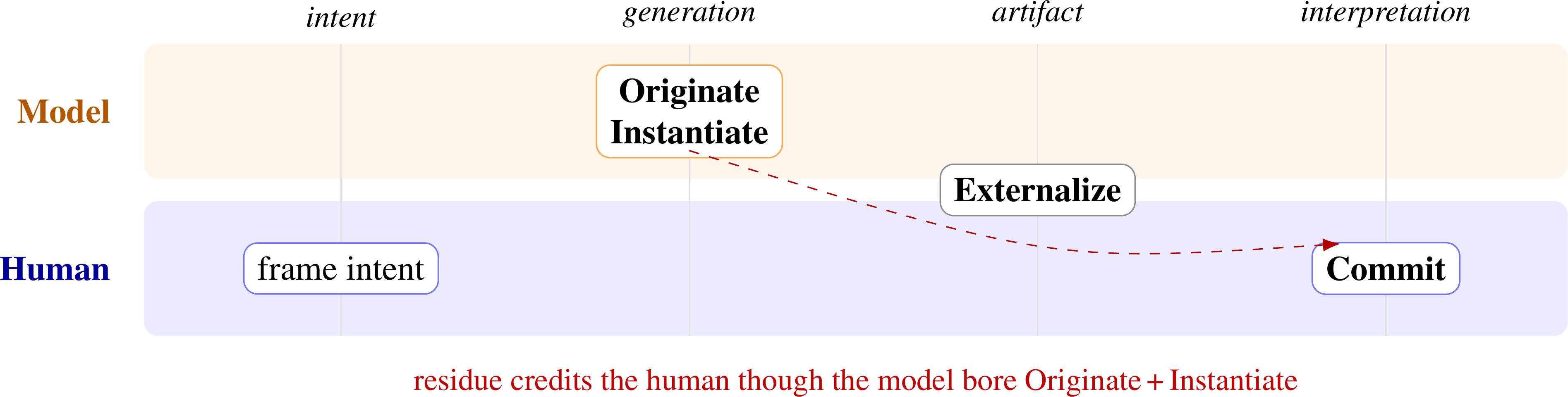}
\caption{Reasoning sub-acts across a generic pipeline. When the model originates and instantiates an element at generation but the human only commits at interpretation, the sub-acts are split across agents and stages. The residue at the end credits the human, so this misalignment is what produces misattribution; when no agent instantiates at all, it produces evaporation.}
\label{fig:subacts}
\end{figure*}

\rev{The four states name what can happen at a handoff, but not how to assign one: transmitted, misattributed, and evaporated can share a residue and differ only in who bore which part of the reasoning, so telling them apart means decomposing the act itself.} Sorting a real pipeline into one of these states takes more than spotting which reasoning element is in play. \rev{We break the reasoning act into smaller pieces, each of which can be assigned to one agent or another and priced on its own.} Four pieces turn out to be enough (Table~\ref{tab:subacts}), and Figure~\ref{fig:subacts} shows how splitting them across agents and stages manufactures the misleading states.

\par\noindent\rev{\textbf{Where the sub-acts come from.} The four sub-acts recombine distinctions the cost-of-reasoning literature already draws. Russell et al.'s cost structure of sensemaking separates searching for a representation, encoding data into it, and externalizing the representation so that later work can build on it~\cite{russell_1993}, which are originate, instantiate, and externalize; Schulze et al.'s timeline of decision costs, the same source as our cost types, supplies the fourth, commit, as the terminal act of endorsing a result~\cite{schulze_2025}. Commit is the piece sensemaking backgrounds and decision-making foregrounds, and it is the one a handoff can peel off from the rest.}

\par\noindent\textbf{Commitment is separable from reasoning.} \rev{Post-LLM systems make the split concrete.} A person can approve a model-produced chart, accept a suggested interpretation, or continue an analysis without having originated or instantiated the key reasoning element. That gap between the cheap act performed and the expensive acts skipped is the mechanism behind misattribution. For some elements, such as a direct inference, \textit{originate} and \textit{instantiate} collapse into a single act, and the schema reduces to three without loss of generality.

\par\noindent\textbf{What ``cost'' refers to.} The cost profiles in the table are not ad hoc, and cost needs a referent independent of the sub-acts or the argument turns circular. We take the vocabulary of representational, algorithmic, and meta-cognitive cost from work that organizes the costs of decision-making across the arc of a decision~\cite{schulze_2025}. Representational cost is the cost of building and maintaining the problem representation; algorithmic cost is the cost of running the operation on it; and meta-cognitive cost is the cost of deciding which operation to run. The sub-acts are where these costs are incurred; they are not what the costs are.

\begin{table}[tb]
\caption{The four sub-acts of a reasoning element at a handoff, and the cost each typically incurs.}
\label{tab:subacts}
\scriptsize
\centering
\begin{tabularx}{\columnwidth}{@{}l R S@{}}
\toprule
\textbf{Sub-act} & \textbf{Function at a handoff} & \textbf{Typical cost profile} \\
\midrule
Originate & Set the content of the reasoning element, such as which question, assumption, or framing matters & Meta-cognitive and representational \\
Instantiate & Perform the substantive reasoning work the element requires & Representational and algorithmic (the bulk) \\
Commit & Endorse the element and take responsibility for using it & Low approval cost \\
Externalize & Render the element recoverable across the handoff in text, annotation, metadata, or design choices & Representational \\
\bottomrule
\end{tabularx}
\end{table}

\par\noindent\textbf{The same split explains evaporation.} \rev{When no agent meaningfully instantiates a reasoning element and externalization produces only a polished artifact rather than a recoverable rationale, the pipeline displays the element while leaving no grounded bearer behind.}

\par\noindent\textbf{Assumptions are the clearest case.} \rev{Handling one well takes all four sub-acts:} some agent must originate what is being taken for granted, instantiate whether it is warranted, commit to it as defensible, and externalize it so the downstream interpreter can recover it. \rev{When the model introduces the assumption, the human merely commits to the final chart, and no one externalizes the premise, the artifact looks thoughtful while carrying an unexamined, misleadingly human-coded assumption.}

%% file: handoff.tex
\section{Reasoning Handoff in post-LLM VA Systems}

\rev{With the state space and its sub-acts in hand, we now turn} to post-LLM visual analytics systems, where the reasoning actually changes hands: a model originates and instantiates elements that a person once owned, so the handoffs multiply, and the cost of reasoning moves between agents far more often than it used to. We read these systems at the granularity of the handoff, looking for the specific points where a reasoning cost cleanly passes or quietly loses its owner, rather than grading a tool as a whole. We begin with the coding that underlies our motivating claim, then walk them across the cost states.

\subsection{Coding recent systems for surfaced reasoning}
\label{sec:coding}

The claim that assumptions are the reasoning element most exposed to hidden cost transfer comes from our exploratory analysis of recent systems. We assembled 60 visual analytics systems published from 2023 to 2026 that integrate a large language model into the analytical workflow, drawn from IEEE VIS, EuroVis, CHI, TVCG, and PacificVis. They range from prompt-level tools such as ChainForge~\cite{arawjo_chainforge_2024} and PromptAid~\cite{mishra_promptaid_2025} to analytic systems such as HypoChainer~\cite{jiang_hypochainer_2026}, which steers a knowledge-graph search from human hypotheses while the model proposes next steps, and ProactiveVA~\cite{zhao_proactiveva_2026}, in which the model initiates suggestions for the analyst to weigh. 

\rev{We included a system only if it had} a substantive interactive visual component, a substantive language-model component, and genuine integration between the two; we excluded papers presenting only algorithms, benchmarks, or surveys. For each system we coded, from its published description, how far each reasoning element in the critical-thinking vocabulary we adopt (purpose, question at issue, information, concepts, assumptions, and inferences) is made available to the human: left implicit, made inspectable but fixed, or made inspectable and contestable. Two annotators coded each system independently after calibrating on a shared subset, a senior adjudicator settled the cases where they diverged, and a language model was used only to extend the agreed coding, with every label it produced checked back against the original paper. Inter-annotator agreement on the \rev{15-system} double-coded subset was high\rev{: mean Krippendorff's $\alpha \approx 0.90$ across the six elements, from $0.79$ for concepts to $1.00$ for purpose, with assumptions among the highest at $0.97$. What raters agreed on most strongly was the pattern the rest of this section turns on, that assumptions are the element most often left implicit.} \rev{We give the full protocol, coding rubric, and per-element agreement in supplemental material.} \rev{Table~\ref{tab:coding} reports the full distribution; we read it as a measured pattern in how systems surface reasoning, not as evidence of what analysts did with them.}

\begin{table}[tb]
\caption{\rev{How the 60 post-LLM systems surface each reasoning element: counts (of 60) coded implicit (0), inspectable-fixed (1), and contestable (2), with inter-annotator agreement (Krippendorff's $\alpha$) on the 15-system double-coded subset. Assumptions are surfaced least.}}
\label{tab:coding}
\footnotesize
\centering
\begin{tabularx}{\columnwidth}{@{}lYYYc@{}}
\toprule
\rev{Element} & \rev{Implicit} & \rev{Fixed} & \rev{Contest.} & \rev{$\alpha$} \\
\midrule
\rev{Purpose}      & \rev{7}  & \rev{23} & \rev{30} & \rev{1.00} \\
\rev{Question}     & \rev{11} & \rev{19} & \rev{30} & \rev{0.95} \\
\rev{Information}  & \rev{7}  & \rev{38} & \rev{15} & \rev{0.85} \\
\rev{Concepts}     & \rev{7}  & \rev{27} & \rev{26} & \rev{0.79} \\
\rev{\textbf{Assumptions}} & \rev{\textbf{19}} & \rev{\textbf{25}} & \rev{\textbf{16}} & \rev{\textbf{0.97}} \\
\rev{Inferences}   & \rev{6}  & \rev{23} & \rev{31} & \rev{0.85} \\
\bottomrule
\end{tabularx}
\end{table}

\begin{figure*}[t]
\centering
\includegraphics[width=6.60in]{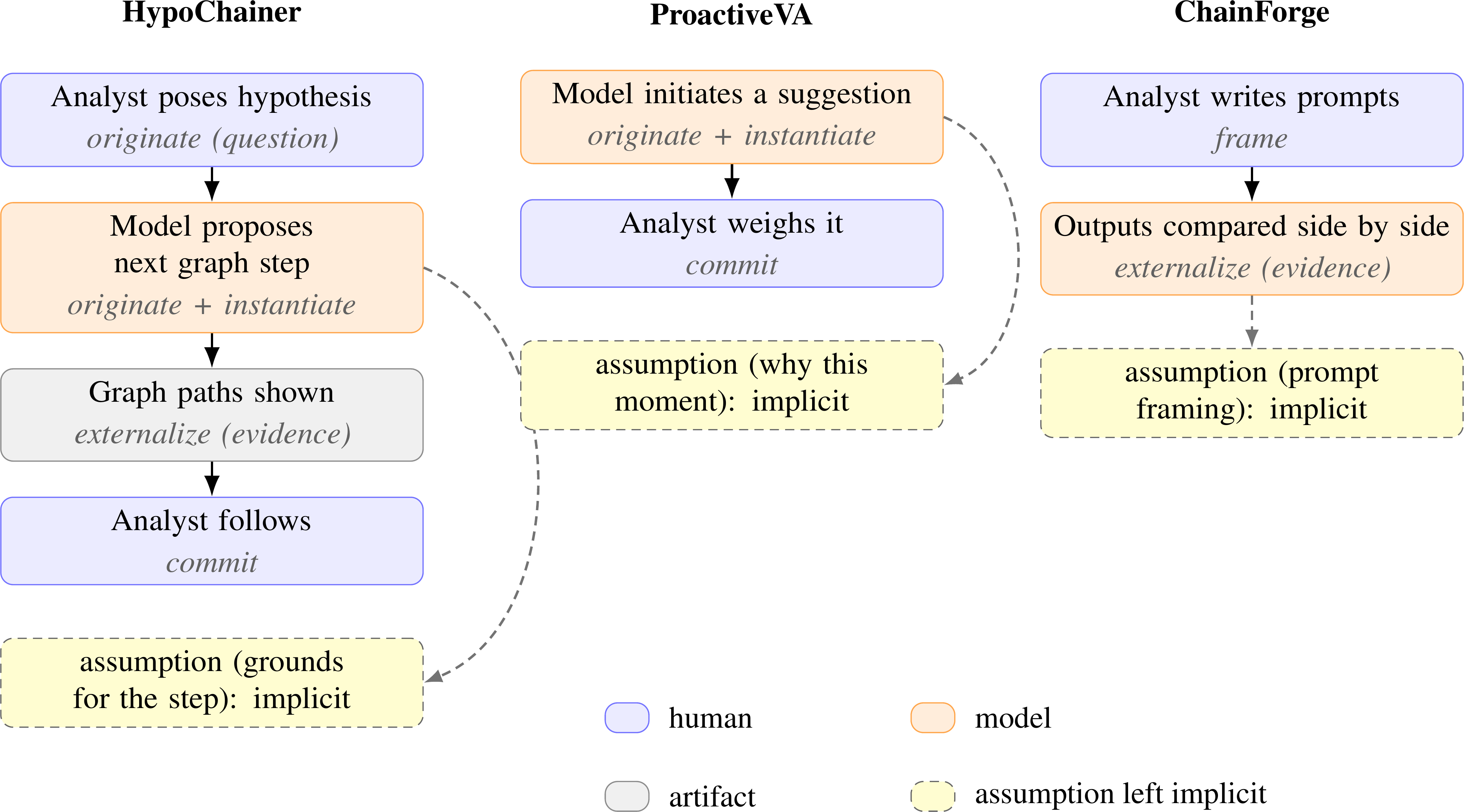}
\caption{Three post-LLM systems read at the handoff: HypoChainer~\cite{jiang_hypochainer_2026}, ProactiveVA~\cite{zhao_proactiveva_2026}, and ChainForge~\cite{arawjo_chainforge_2024}. Each panel abstracts a system's workflow into its handoffs and names the sub-act each agent performs. In all three, the question, the evidence, and the inference are externalized and open to inspection, while the assumption the model reasons from is never externalized (dashed box), so it stays implicit at the handoff. These are schematic diagrams of the reasoning flow, not reproductions of the systems' interfaces.}
\label{fig:examples}
\end{figure*}

That pattern is consistent. Assumptions are the element these systems surface least\rev{: left implicit in 19 of the 60 systems (32\%) and made contestable in only 16 (27\%), the lowest of any element (mean $0.95$ on a $0$--$2$ scale, against $1.1$--$1.4$ for the other five)}. In most of the systems we examined, the premises behind a model's wrangling, grouping, or interpretation choices are neither shown nor made contestable, even in systems that expose their questions, evidence, and inferences well\rev{; in 11 systems (18\%) the question, the evidence, and the inference were each at least inspectable while the assumption alone stayed implicit}. Three cases from the set show the shape of the gap (Figure~\ref{fig:examples}). HypoChainer~\cite{jiang_hypochainer_2026} displays the hypothesis and the graph paths it follows, yet the grounds for each next step it proposes are not laid out for the analyst to dispute; ProactiveVA~\cite{zhao_proactiveva_2026} surfaces the recommendations it raises on its own but not the premise that made a moment worth interrupting; and ChainForge~\cite{arawjo_chainforge_2024} sets prompts and their outputs side by side for comparison while the assumptions folded into each prompt's framing stay inside the prompt. In every one, the question, the evidence, and the inference are open to inspection, and the assumption is the single element left implicit. That is the profile that produces misattribution and evaporation: an assumption originated and instantiated by the model, committed to by the human, and never externalized as a recoverable rationale leaves a residue that looks human-authored and grounded when it is neither. The two systems below make this concrete at particular handoffs.

\subsection{Locating the cost states in real workflows}

\par\noindent\textbf{PhenoFlow: misattribution at the wrangling handoff.} In PhenoFlow, the language model works as a data wrangler, turning a neurologist's natural-language intent into executable code, while the neurologist explores and supervises the results through visualization and interaction~\cite{kim_phenoflow_2025}. The handoff that matters is the one where intent becomes wrangled data. The model originates and instantiates the choices that define a cohort or transform irregular blood-pressure measurements, and the neurologist sees the resulting charts. If the neurologist works through whether those wrangling choices are warranted, the reasoning is transmitted. If the neurologist only endorses the output, \rev{the model bore the cost of the wrangling assumptions} while the interaction trace records a neurologist-directed analysis. The assumption is present, consequential, and credited to the wrong agent (Figure~\ref{fig:phenoflow}).

\par\noindent\textbf{LEVA: from offloaded to misattributed.} LEVA recommends insights for the next analytic step and, at the summarization stage, retraces the interaction history to generate an insight report~\cite{zhao_leva_2025}. When the model recommends an insight and the analyst adopts it with the recommendation visible as a recommendation, the element is offloaded and the trace stays faithful. When that adopted insight then flows into a generated report as part of the analyst's narrative, the residue can present model-originated reasoning as analyst-authored, which is misattribution. The slide is not a flaw in the system but a property of the handoff: the same element is faithfully credited at the moment of recommendation and misleadingly credited once it is folded into a first-person report, and nothing in the residue marks the transition. The same system supports both states depending on how the handoff is preserved (Figure~\ref{fig:leva}).

\par\noindent\textbf{Evaporation: the insight no one grounded.} Evaporation is the hardest state to point to directly, and it is the state our coding motivates rather than confirms. Consider LEVA's summarization once more. Suppose the system surfaces a recommended insight, no one checks whether it holds, and it reaches the report as a single polished line rather than as a rationale anyone could recover. The artifact then carries an insight that no agent grounded. What settles the case is not whether a rationale can be produced afterward, since the model will always produce one, but whether any handoff instantiated the insight when it was formed. If none did, no one grounded it, which is evaporation rather than offloading. The coding pattern is what makes this concrete: because these systems surface assumptions least, an assumption is also the element most likely to travel a whole pipeline with no instantiation event, which is the temporal signature of evaporation. Whether current systems routinely produce this state is an empirical question our coding cannot settle, since it shows the symptom of weak assumption surfacing and not the mechanism. We include evaporation because the pipeline structure makes it possible, and because an evaluation that cannot represent it will read it as success.

\par\noindent\textbf{One residue, several cost states.} These examples matter because the same chart, dashboard state, or interaction trace can correspond to different cost states underneath. The residue can look equally coherent whether reasoning was internalized by the human, delegated explicitly to the model, credited to the wrong party, or left insufficiently grounded. This is why the evaluation target must shift from output quality alone to the handoff conditions that produced it. In high-consequence settings, a clinician acting on a model-defined cohort or an analyst briefing a decision, that shift is what keeps a coherent-looking result from passing as a sound one.

%% file: instrumenting.tex
\section{Instrumenting the Handoff}

Once the residue can mislead about who reasoned, an evaluator needs somewhere else to look. So we move the point of measurement off the finished artifact and back onto the handoffs that produced it, where a more revealing set of questions opens up. Instead of asking only whether a participant reached the right answer or told a convincing story about it, we ask which reasoning elements were live at each handoff, which sub-acts each agent actually performed, and whether the residue reported that division of labor honestly. Making those questions answerable takes two steps: first facing a circularity the framework \rev{cannot avoid}, then building probes that surface the evidence the artifact never recorded.

\par\noindent\textbf{Breaking the circularity.} \rev{There is a circle at the heart of this proposal, and naming it is the first step to working past it. A state depends on whether a cost was borne, whether a cost was borne depends on the sub-acts, and the sub-acts would normally be read off the pipeline, yet our whole premise is that the pipeline's residue is unreliable evidence of who reasoned. The way out is not to read attribution off the residue at all, but to generate evidence the residue never held. Instrumenting a handoff, together with the transfer test below, breaks the circle: it produces behavioral, temporal, and reconstruction signals that were never in the trace, and an evaluator reads those, not the polished artifact.}

\par\noindent\textbf{The transfer test.} \rev{The most direct probe is a transfer test.} Remove the model, or remove the artifact that carried the earlier reasoning, and ask what the human can reconstruct or perform unaided after a delay. \rev{What they can still do is partial evidence that the human instantiated at least some of the reasoning cost, rather than merely committing to an output.} This does not imply that more effort is always better. The point is selective: some costs are worth offloading, but \rev{the assumptions and inferences tied to commitment should not slip away unrecorded}.

\par\noindent\textbf{Three failure modes of the transfer test.} The transfer test is a probe, not a clean readout, and three of its failure modes are already documented. Re-derivation is not prior cost: a participant may reconstruct the reasoning fresh at test time without having borne it during the pipeline, which would read as transmitted, or fail to reconstruct despite having reasoned earlier and simply forgotten, which would read as evaporated or misattributed. Offloading can also raise later performance rather than lower it, since saving one item can improve memory for subsequent material~\cite{runge_2019}, so retained performance does not move monotonically with internalized cost and \rev{the probe can point the wrong way}. And the paradigm is not new: Gajos and Mamykina~\cite{gajos_mamykina_2022} ran essentially this design under the name incidental learning and found that the form of AI assistance changes what people learn, with learning gains appearing only when participants had to reach their own conclusion rather than receive one, which is our commit-versus-instantiate distinction observed on a subsequent test. We therefore treat the transfer test as one triangulating probe with these failure modes stated, read alongside the lighter proxies rather than as a single verdict.

\begin{figure}[tb]
\centering
\includegraphics[width=2.14in]{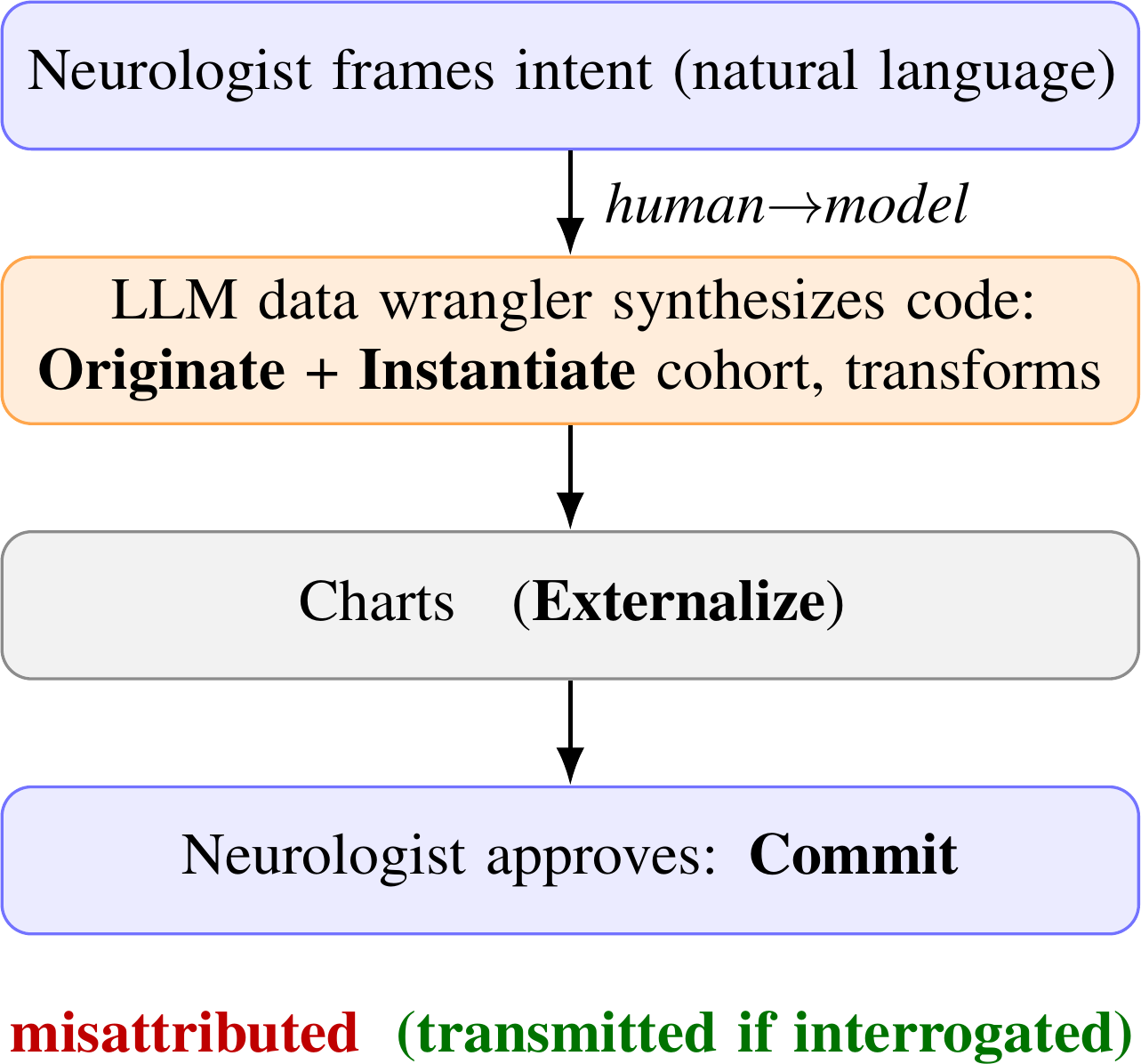}
\caption{PhenoFlow at the wrangling handoff. The model originates and instantiates the cohort definition and transforms; the neurologist only commits by approving the charts, so the residue credits them for reasoning the model performed: \textbf{misattributed}. If the neurologist instead interrogates and revises the wrangling assumptions, the same handoff is \textbf{transmitted}. Blue: human. Orange: model. Grey: artifact.}
\label{fig:phenoflow}
\end{figure}

\par\noindent\textbf{Lighter proxies, matched to sub-acts.} For costs that do not leave rich behavioral traces, lighter proxies are still possible. Response time can reflect algorithmic burden, reconstruction or paraphrase probes can test representational uptake, and effort reports can help reveal when the human experienced little more than approval cost. None of these proxies is sufficient on its own, but all are more aligned with the object of interest than endpoint comprehension scores alone. Table~\ref{tab:probes} summarizes which probe most directly targets each sub-act: transfer and reconstruction bear on instantiation, paraphrase on representational uptake and externalization, response time on algorithmic cost, and effort reports on the meta-cognitive sense of cost, which is itself the most miscalibrated signal and so the weakest when used alone.

\begin{figure}[tb]
\centering
\includegraphics[width=2.14in]{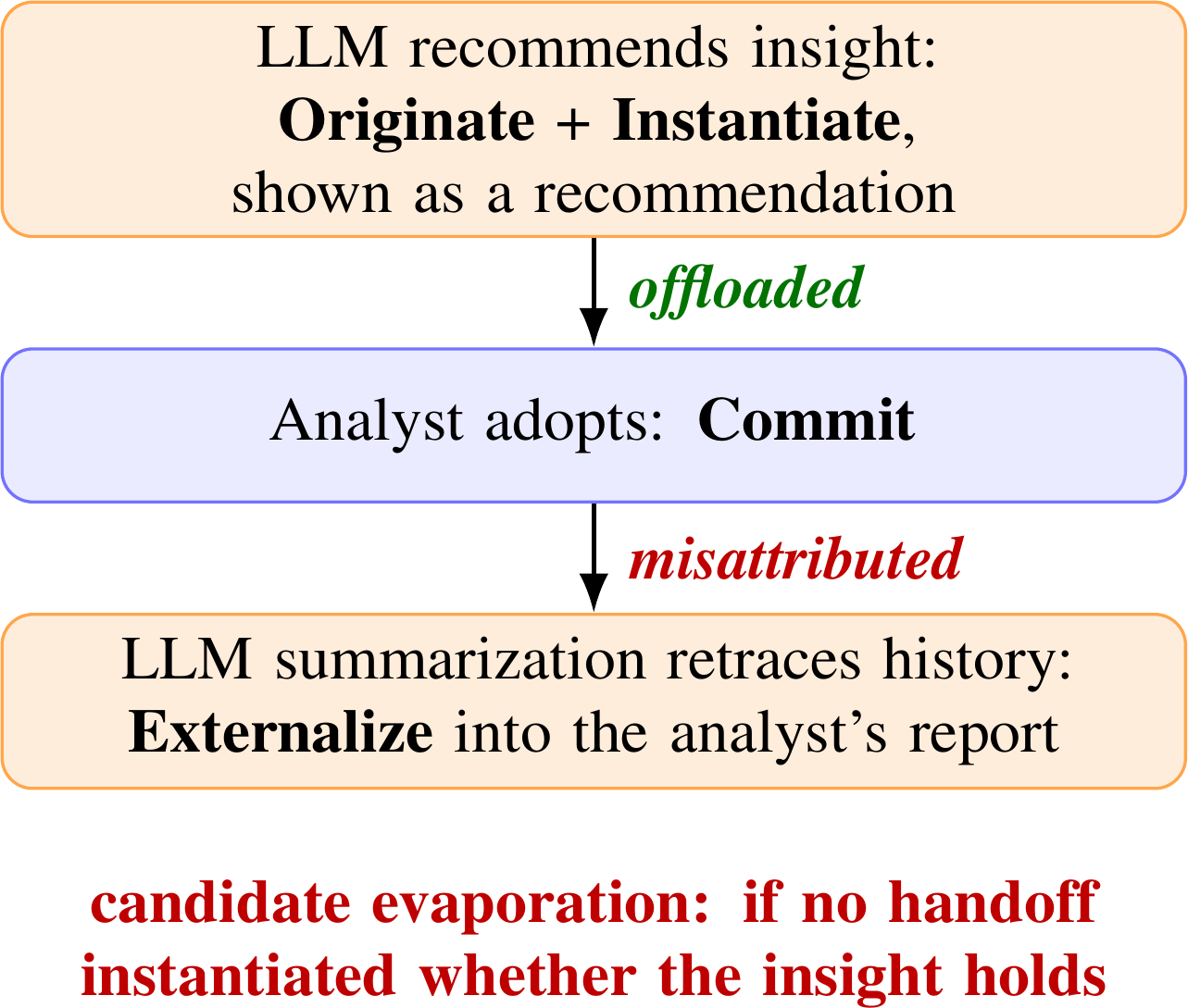}
\caption{LEVA across the insight handoff. A recommended insight begins \textbf{offloaded}: the model bears the cost, and the residue shows it as a recommendation. Once summarization weaves that insight into a report under the analyst's name, the same element becomes \textbf{misattributed}. If no handoff is ever instantiated, whether the insight holds, it is a candidate for \textbf{evaporation}.}
\label{fig:leva}
\end{figure}

\par\noindent\textbf{Instrumentation changes what it measures.} One honest caveat about instrumentation itself: requiring externalization and inserting probes changes the residue and can change the reasoning, so measuring attribution partly manufactures the faithful trace it looks for. We treat this as much a feature as a confound, because forcing externalization at a handoff is also a mitigation, of a piece with the cognitive forcing functions shown to reduce overreliance~\cite{bucinca_2021}.

\par\noindent\textbf{Why the ensemble is needed.} \rev{A worked case shows what one probe cannot resolve, and how the ensemble does.} Suppose an analyst commits to a chart whose truncated baseline embeds an assumption, and at test we remove the model and ask them to justify the truncation. The transfer test alone is ambiguous, because a fluent justification is consistent with transmitted, where the analyst instantiated the assumption during the pipeline, and equally with evaporated, where they instantiate it for the first time at the test, which is the re-derivation confound. A second signal breaks the tie. A paraphrase probe asks not for any justification but for the specific warrant the encoding used, and genuine instantiation reproduces that warrant, whereas fresh confabulation tends to supply a generic one that does not match the assumption actually embedded. If the analyst's account carries no such specific warrant, the pipeline residue contains none, and process traces show no instantiation event when the chart was made, the element reads as evaporated despite a confident test-time reconstruction. No single probe delivers this. \rev{The ensemble, not any single probe, produces the disambiguation, which is what triangulation means here.}

A handoff-sensitive evaluation also shifts the evaluator's position, which we take up next.

%% file: evaluator.tex
\section{The Evaluator as a Participant}

Every instrument in the previous discussion assumed someone standing outside the handoff, looking in. \rev{In a human-AI pipeline the evaluator rarely has that vantage point, and losing it changes what an evaluation can be trusted to report.}

\begin{table}[tb]
\caption{Which probe gives the strongest signal for each sub-act. Effort reports are included, but are the most miscalibrated and so carry the least weight.}
\label{tab:probes}
\footnotesize
\centering
\begin{tabularx}{\columnwidth}{@{}lYYYY@{}}
\toprule
 & Transfer & Paraphrase & Response & Effort \\
 & test & probe & time & report \\
\midrule
Originate    & \checkmark &            &            & \checkmark \\
Instantiate  & \checkmark & \checkmark & \checkmark &            \\
Commit       &            &            &            & \checkmark \\
Externalize  &            & \checkmark &            &            \\
\bottomrule
\end{tabularx}
\end{table}

\par\noindent\textbf{Participant and judge at the same seam.} \rev{Here the argument departs most sharply from existing constructs.} In a distributed pipeline the human is often both a participant in a handoff and the party asked to judge whether reasoning transferred across it, and these two roles can fall on opposite sides of the same seam. When the model originates and instantiates an element, and the human only commits to it, the human is then asked to \rev{judge a transfer they had no part in}. The reliance literature keeps evaluator and participant separate by design, so this configuration is a new evaluation problem rather than a harder version of an old one.

\par\noindent\textbf{Introspection is the wrong instrument.} \rev{Asking the participant to introspect cannot resolve it, because the missing cost is precisely what they did not pay}, and self-assessment of that cost is what the evidence says is least reliable. The illusion of explanatory depth means a person's sense of understanding persists when the substance is absent~\cite{rozenblit_keil_2002, chromik_2021}; outside assistance inflates confidence in one's own grasp~\cite{fisher_oppenheimer_2021}; and meta-cognitive self-assessment of competence is miscalibrated in ways that distort reliance~\cite{he_2023}. An evaluator who is also the participant is therefore the worst-placed observer of whether they bore the cost. A study that asks participants how much the AI helped, or whether they understood an explanation, elicits exactly the meta-cognitive judgments most likely to be distorted; our account suggests replacing them with probes that do not depend on introspective accuracy, such as delayed reconstruction and warrant-specific paraphrasing. In visualization evaluation, where think-aloud protocols and self-reported comprehension are common, these become suspect whenever the participant did not originate or instantiate the reasoning they describe. The consequence for design is that evaluation must externalize the division of labor at each handoff and generate independent evidence of it, rather than resting on the participant's own account, which is the one account guaranteed to be blind in the relevant way.

\par\noindent\textbf{Where independent evidence could come from.} That evidence has to come from somewhere, and one candidate is the architecture itself. In neuro-symbolic pipelines, where part of the reasoning runs in an explicit symbolic form such as a derivation or a constraint solve, an instantiation event leaves a structured, checkable record by construction, one that does not route through the participant's introspection the way a regenerated rationale does~\cite{garcez_lamb_2023, chaudhuri_2021}. That substrate also makes the division of labor countable rather than only arguable: each load-bearing step can be attributed to the agent that produced it, and a human's commitment can be checked against whether the steps it rests on are ones they actually instantiated. Symbolic structure does not dissolve the problem, since the neural part stays opaque and a trace can still be assembled after the fact, but it marks a concrete setting in which reasoning cost could be measured at the handoff rather than inferred from the endpoint.

%% file: relatedwork.tex
\section{Related Work}

We borrow from several interdisciplinary threads at once, so this section names those debts and marks \rev{what dynamic cost attribution adds to each}. Four matter most to the argument: appropriate reliance and overreliance in human–AI teams, cognitive offloading, analytic provenance in visualization, and distributed cognition. We take them one at a time, keeping what each contributes and marking where it stops short. None of them makes central what our framework measures: which agent bore the cost of a given reasoning element, tracked handoff by handoff as the work changes hands. Where these literature threads can only infer the division of labor from the finished result, tracking cost across each handoff lets an evaluator point to the exact place where the reasoning passed from one agent to another.

\par\noindent\textbf{Appropriate reliance and overreliance.} The misattributed state, where the human approves or lightly edits an AI-produced element so the residue looks human-authored, is the phenomenon this community has studied for several years as overreliance. Bansal et al.~\cite{bansal_2021} found that adding explanations to AI recommendations increased human acceptance without improving complementary team accuracy, which is our misattribution mechanism: participation rose while the reasoning cost remained unchanged. Bu\v{c}inca et al.~\cite{bucinca_2021} traced the cause, showing that people seldom engage analytically with each recommendation and instead adopt heuristics about when to accept, and that cognitive forcing functions reduce this overreliance. What dynamic cost attribution adds is the unit of analysis. Reliance work scores a single accept-or-reject decision at one human--AI seam, whereas we decompose the reasoning act into sub-acts and track their attribution across every handoff, including model-to-model and human-to-artifact-to-human, where no accept-or-reject decision is visible at all.

\par\noindent\textbf{Cognitive offloading.} Our offloaded state is the offloading literature's construct, and we should engage its findings rather than call offloading merely benign. \rev{Offloading decisions track a person's meta-cognitive confidence as much as their actual ability}~\cite{risko_gilbert_2016}. That matters for our claim that offloading stays faithful: if a delegation is chosen on miscalibrated confidence, the delegation is visible, but its warrant is not, which blurs the boundary between offloaded and misattributed. We therefore treat offloading not as a good-or-bad verdict but as one cell in a state space whose neighboring cell it can silently become.

\par\noindent\textbf{Analytic provenance.} This is the closest neighbor in the visualization literature. Our whole argument about residue, whether the trace faithfully indicates who bore the cost, is the analytic-provenance question. Ragan et al.~\cite{ragan_2015} \rev{gave the field an organizational framework of provenance types} spanning data, visualization, and interaction, along with the purposes they serve. Our \textit{externalize} sub-act is a request for provenance of reasoning rather than of actions, and our complaint that residue is unreliable is a claim about the limits of interaction provenance as evidence of who reasoned. The sharp point is this: existing provenance frameworks assume a single analyst whose captured actions stand in for their reasoning, and the AI-mediated setting breaks exactly that assumption. Provenance records what was done. It does not record which agent bore the cost of deciding it should be done. \rev{Two debts sharpen the boundary. The idea that reasoning has a cost structure is not ours: Russell et al. priced the sensemaking operations of searching for a representation, instantiating it, and shifting it~\cite{russell_1993}, and both that account and the provenance frameworks after it model a single analyst whose costs and captured actions stand in for their reasoning. Handoffs predate AI, too, and credit across human collaborators has always mattered. What the human--AI seam changes is that two agents' residues now intermingle in one trace, and the party best placed to report the handoff is often a participant who cannot introspect a cost they never paid, so neither single-analyst provenance nor human-to-human credit settles who reasoned.}

\par\noindent\textbf{Distributed cognition.} This thread is related because it describes the very setting we evaluate: distributed cognition and the extended mind hold that cognition routinely spans people and artifacts and has no single well-defined locus~\cite{hutchins_1995, clark_chalmers_1998}, which is exactly the arrangement a human--AI visual analytics pipeline creates. Our apparatus, by contrast, is bearer-attribution throughout. Where that tradition treats the human, the model, and the chart as one reasoning system, we ask which component bore the cost, which reimposes a boundary that the field spent decades dissolving. Distributed cognition is a theory of how cognition works; ours is a theory of how to evaluate it, and evaluation is unavoidably about credit and accountability, which require a bearer even when the underlying cognition is genuinely distributed. Dynamic cost attribution does not deny that the system reasons together. It asks whether the human's commitment is backed by a cost the human paid because, on our definition, that is what critical thinking consists of. The distributed system can reason well, while the human commits to the conclusion that they did no work to earn, and that gap is exactly what evaluation must see.

The canonical design and taxonomy frameworks in visualization and learning sit further from the phenomenon than the threads above, because each measures something other than who bore the reasoning cost: the level of an output, the difficulty of an interaction, or the validity of a design. Bloom's taxonomy and its revisions~\cite{bloom_1956, anderson_krathwohl_2001} classify the cognitive level an output demonstrates, so they score the endpoint a reader reaches and say nothing about who along the pipeline paid to reach it. Norman's gulfs of execution and evaluation~\cite{norman_2013} map onto our handoffs but describe interaction difficulty rather than reasoning cost, and carry no account of which agent bore it. \rev{Munzner's nested model~\cite{munzner_2009} comes closest, but like the provenance frameworks it assumes a single designer whose decisions are open to inspection, so it cannot represent a threat where the reasoning changes hands mid-pipeline, exactly the assumption dynamic cost attribution removes.} Across these literatures, our contribution is to make reasoning-cost attribution the central evaluative object and to give it a concrete state space and sub-act decomposition that can be instrumented in human--AI visual analytics pipelines.

%% file: discussion.tex
\section{Discussion}

\rev{Before we close, we draw out what this work implies for visual analytics research and some of the unaddressed aspects of our position.}

\par\noindent\textbf{Offloading is not the enemy.} The practical value of this position is not that it rejects AI assistance. On the contrary, explicit offloading can be efficient and desirable, especially when models handle extraction, retrieval, or summarization burdens transparently. The concern is evaluative blindness: current practices often treat convincing outputs as evidence of critical thinking, even when the handoff structure hides who actually reasoned and who merely inherited the residue.

\par\noindent\textbf{The empirical case.} The post-LLM visual analytics literature gives this concern immediate plausibility, and recent evidence from adjacent settings makes it more than plausible. In a survey of 319 knowledge workers, higher confidence in generative AI was associated with less enacted critical thinking, and the work itself shifted from generation toward verification, integration, and task stewardship~\cite{lee_2025}. That shift is our sub-act story stated empirically: the expensive acts of originating and instantiating migrate to the model, and the human is left holding the cheaper acts of commitment and stewardship. Our own reading of 60 recent systems points the same way from the design side: the reasoning element they surface least, assumptions, is exactly the one whose silent transfer the framework is built to catch. That combination makes handoff-sensitive evaluation more necessary, not less.

\par\noindent\textbf{Two practical consequences.} Two practical consequences follow. For designers, this suggests deciding in advance which sub-acts the model may offload, how that delegation will be made visible, and which assumptions and inferences the human must instantiate before committing. For evaluators, it suggests asking not only whether participants reach correct answers, but whether they can later reconstruct and warrant the assumptions their charts encode, unaided.

\par\noindent\textbf{What the framework cannot yet see.} What we have described is a target for evaluation, and an agenda for building the instruments that would hit it, rather than a finished measurement. The right way to read cost attribution is as a program the community builds against, one in which disagreement among instruments is itself part of the finding rather than an embarrassment to smooth over. The limits are real and worth naming as plainly as the claims. Detecting an instantiation event that left no residue is still the open problem the framework identifies rather than solves; a fluent model can reconstruct any rationale on demand, so no single artifact settles whether a cost was borne. The probes we propose provide evidence of the missing residue, but each is confounded, and the ensemble softens the ambiguity without resolving it. Instrumentation also disturbs what it measures, so the faithful trace it yields is partly a product of the measuring. None of this argues for going back to endpoints, which are blind to the distinction altogether. It argues for building the instruments and staying honest about where they still disagree.

\section{Conclusion and Future Work}

We have argued that in AI-mediated visual analytics, critical thinking is best judged not from the artifact at the end of a pipeline but from how the cost of reasoning is borne, transferred, or lost at each handoff along the way. The position opens more than it settles, and five lines of work follow directly.

\par\noindent\textbf{Building and validating the instruments.} The probe ensemble sketched here, a delayed transfer test, a warrant-specific paraphrase, response time, and an effort report, needs to become a concrete protocol and be checked where the answer is already known, on constructed pipelines in which we control which agent instantiates which element, before it is trusted on live sessions.

\par\noindent\textbf{The residue-free instantiation problem.} The hardest open question is catching an instantiation event that left no trace. Because a fluent model can reconstruct any rationale on demand, progress will come either from capturing the act as it happens through process instrumentation or from a discriminator that a reconstruction cannot counterfeit.

\par\noindent\textbf{From motivation to measurement.} The 60-system coding stands here as motivation. Promoting it to a measured finding, with reported agreement and attribution tracked per sub-act rather than at the surface, would let the assumption gap be reported as a result rather than a pattern.

\par\noindent\textbf{Beyond two parties.} The state space assumes a single human-model seam. Multi-agent pipelines multiply the model-to-model handoffs at which a cost can quietly evaporate, and carrying the account over to them is where it will be most tested.

\par\noindent\textbf{Quantifying cost in neuro-symbolic pipelines.} Where reasoning is carried in an explicit symbolic form, the state space could apply per derivation step rather than to an opaque endpoint~\cite{chaudhuri_2021}, so that who bore each element's cost becomes a count instead of an inference. Pairing symbolic traces with the probes above is a concrete route toward measuring the attribution that this paper can so far only frame.

\rev{We therefore recommend a narrower but sharper object of evaluation}: the attribution of reasoning cost across encode--decode boundaries. Human--AI visualization pipelines should be judged not only by whether they produce intelligible artifacts, but also by whether the right reasoning costs were borne by the right agents and whether the handoffs faithfully preserved that fact. That is the question this paper puts at the center of evaluation: not whether the visualization is right, but who paid for it.

\section{Acknowledgment}

This work was supported in part by the National Science Foundation (NSF) grants 2312932 and 2326195.

\section*{\rev{Use of AI}}
\rev{We used a large language model~(LLM) in two supporting roles. In the coding of Section~\ref{sec:coding}, we extended our agreed labels to the remaining systems, and we verified every label it produced against the source paper. In preparing the manuscript, we used an LLM-based assistant, specifically Claude Opus 4.8, to progressively edit and refine the text for clarity and cogency. The claims, analysis, and framing are our own.}